\pdfoutput=1
\documentclass[10pt,twocolumn,letterpaper]{article}
\usepackage[T1]{fontenc}
\usepackage{newtxtext}
\usepackage[margin=0.75in,columnsep=0.25in]{geometry}
\usepackage[numbers,sort&compress]{natbib}

\usepackage{hyperref}
\hypersetup{colorlinks=true,linkcolor=black,citecolor=black,urlcolor=black}
\usepackage{titlesec}

\usepackage{caption}
\usepackage{tabularx}
\usepackage{multirow}   
\usepackage{array}
\usepackage{longtable}
\usepackage{booktabs}

\usepackage{float}
\usepackage{placeins}

\usepackage{graphicx}
\usepackage{xcolor}

\usepackage{fvextra}

\usepackage{amsmath}
\usepackage{amssymb}
\makeatletter
\@ifundefined{XeTeXrevision}{\@ifundefined{directlua}{%
\usepackage{newunicodechar}%
\let\hhtx@nuc\newunicodechar
\def\newunicodechar#1#2{\ifcsname u8:\detokenize{#1}\endcsname\else\hhtx@nuc{#1}{#2}\fi}%
\newunicodechar{∈}{\ensuremath{\in}}\newunicodechar{∉}{\ensuremath{\notin}}%
\newunicodechar{≤}{\ensuremath{\leq}}\newunicodechar{≥}{\ensuremath{\geq}}%
\newunicodechar{≠}{\ensuremath{\neq}}\newunicodechar{≈}{\ensuremath{\approx}}%
\newunicodechar{×}{\ensuremath{\times}}\newunicodechar{±}{\ensuremath{\pm}}%
\newunicodechar{−}{\ensuremath{-}}\newunicodechar{∼}{\ensuremath{\sim}}%
\newunicodechar{∝}{\ensuremath{\propto}}\newunicodechar{∞}{\ensuremath{\infty}}%
\newunicodechar{∑}{\ensuremath{\sum}}\newunicodechar{√}{\ensuremath{\surd}}%
\newunicodechar{→}{\ensuremath{\rightarrow}}\newunicodechar{·}{\ensuremath{\cdot}}%
\newunicodechar{α}{\ensuremath{\alpha}}\newunicodechar{β}{\ensuremath{\beta}}%
\newunicodechar{γ}{\ensuremath{\gamma}}\newunicodechar{δ}{\ensuremath{\delta}}%
\newunicodechar{ε}{\ensuremath{\epsilon}}\newunicodechar{θ}{\ensuremath{\theta}}%
\newunicodechar{κ}{\ensuremath{\kappa}}\newunicodechar{λ}{\ensuremath{\lambda}}%
\newunicodechar{μ}{\ensuremath{\mu}}\newunicodechar{π}{\ensuremath{\pi}}%
\newunicodechar{ρ}{\ensuremath{\rho}}\newunicodechar{σ}{\ensuremath{\sigma}}%
\newunicodechar{τ}{\ensuremath{\tau}}\newunicodechar{φ}{\ensuremath{\phi}}%
\newunicodechar{ω}{\ensuremath{\omega}}\newunicodechar{Δ}{\ensuremath{\Delta}}%
\newunicodechar{Σ}{\ensuremath{\Sigma}}\newunicodechar{Φ}{\ensuremath{\Phi}}%
\newunicodechar{Ω}{\ensuremath{\Omega}}\newunicodechar{…}{\ldots}%
\let\newunicodechar\hhtx@nuc
}{}}{}
\makeatother

\usepackage{microtype}
\makeatletter
\@ifpackageloaded{hyperref}{%
  \hypersetup{%
    colorlinks=true,%
    linkcolor={black!75!blue},%
    citecolor={black!70!green},%
    urlcolor={black!60!blue},%
    breaklinks=true%
  }%
}{}
\makeatother

\providecommand{\tightlist}{\setlength{\itemsep}{0pt}\setlength{\parskip}{0pt}}

\providecommand{\htmlcenterskip}{4pt}

\providecommand{\Description}[2][]{}

\usepackage{xurl}

\usepackage{newtxmath}

\titleformat{\section}{\normalfont\large\bfseries}{\thesection}{0.6em}{}
\titleformat{\subsection}{\normalfont\normalsize\bfseries}{\thesubsection}{0.5em}{}
\titlespacing*{\section}{0pt}{12pt plus 4pt minus 4pt}{6pt plus 2pt minus 2pt}
\titlespacing*{\subsection}{0pt}{8pt plus 4pt minus 4pt}{2pt plus 2pt minus 1pt}

\title{\Large\bfseries Bad Driver, Bad Car or Bad Road? Fair Fuel Attribution from Mixed Fleet Telematics}
\author{Alexander Apartsin$^{1}$, Yehudit Aperstein$^{2}$\\[3pt]\normalsize $^{1}$School of Computer Science, Holon Institute of Technology (HIT), Holon, Israel\\\normalsize $^{2}$Intelligent Systems, Afeka Academic College of Engineering, Tel-Aviv, Israel}
\date{}

\begin{document}
\makeatletter
\twocolumn[{%
\vspace*{-1.5\baselineskip}
\@maketitle
\vspace{-1.2\baselineskip}
\noindent\begin{minipage}{\textwidth}
\small\noindent\textbf{Abstract.} Fuel is a fleet's main energy cost and the source of its CO\textsubscript{2}. Fleets want to know which drivers waste fuel, which vehicles burn too much and which road segments are costly, but a driver mostly drives one vehicle, so a wasteful driver and a thirsty vehicle look alike. We present a method that scores all three against one expected-fuel model (road segment, week and vehicle type), separates driver from vehicle through the weeks in which vehicles change hands, reports which drivers the data cannot yet judge, flags a driver when the lower end of a 90\% interval clears a threshold the fleet sets, and plans the extra vehicle swaps that settle the most open decisions. We evaluate the driver side by planting drivers into 14,221 real trips of 196 vehicles from the Vehicle Energy Dataset. With vehicles lent in 10\% of weeks and a threshold of 0.05 in log fuel, it finds 48\% of wasteful drivers while flagging 0.45\% of innocent ones; a vehicle-adjusted ranking finds 20\% while flagging 0.7\%. At a threshold of 0.075 it wrongly flags at most 0.6\% of drivers within tolerance under ten departures from the evaluation world, and at most 1.5\% at driver spreads measured on real shared cars. Targeted swaps beat random and variance-minimising swaps at every budget tested. On the real data, costly road segments are stable across disjoint halves of the fleet (rank agreement 0.91), and a vehicle's excess fuel and its long-term fuel trim are two stable, uncorrelated signals.

\smallskip\noindent\textbf{Keywords:} eco-driving; fuel consumption; CO\textsubscript{2} emissions; fleet management; telematics; driver behaviour; road infrastructure
\end{minipage}
\vspace{1.2\baselineskip}
}]
\makeatother
\thispagestyle{plain}

\section{Introduction}\label{s1}

Fuel is a major operating cost of a road fleet, and fleets now log every trip through on-board diagnostics and telematics. The logs invite three management questions. Which drivers should be coached? Which vehicles should go to the workshop? Which road segments cost the fleet most, so that routes or signal timing can be changed? Each lever is large: eco-driving can cut the fuel use and emission rates of light-duty vehicles substantially \cite{ref1}, and acceleration choices alone move a vehicle's energy use and CO\textsubscript{2} emissions \cite{ref2}. All three answers come from the same number, the fuel each trip used, and that number mixes the three causes.

The mixing is severe. Most fleets assign a vehicle to a driver, so a driver's trips are, with few exceptions, that vehicle's trips, and a wasteful driver and a thirsty vehicle leave the same trace. Routes add a second confound: a driver on congested city routes uses more fuel per kilometre than one on suburban arterials without driving any worse. The usual fleet report ranks drivers by average fuel per kilometre and singles out the worst 10\%; in our experiments it flags 8 to 9\% of the drivers whose true excess is within the fleet's tolerance, so about four in five of its flags fall on drivers who are not wasteful (Section 6.4).

The information that separates driver from vehicle exists in most fleets but is small: the occasional week in which a vehicle changes hands because of a holiday, a breakdown or a shift swap. Labour economics faced the same structure when separating worker from firm effects in wages, where only workers who change firms link the two. Effects are comparable only within a connected set, and estimates are biased and noisy when few movers link it \cite{ref3}, \cite{ref4}, \cite{ref5}, \cite{ref6}. Health-care provider profiling and teacher value-added analysis add the decision side: flag a unit only when its interval clears a standard, and shrink noisy units toward the mean \cite{ref7}, \cite{ref8}, \cite{ref9}. We bring both to fleet fuel and add what a fleet specifically needs: a road model pooled over all vehicles, a vehicle-type prior, driver, vehicle and road effects scored against one expected-fuel model, and a planner that tells the fleet which swaps to schedule. Figure 1 shows the pipeline.

\begin{figure*}[t]
\centering
\includegraphics[width=\textwidth]{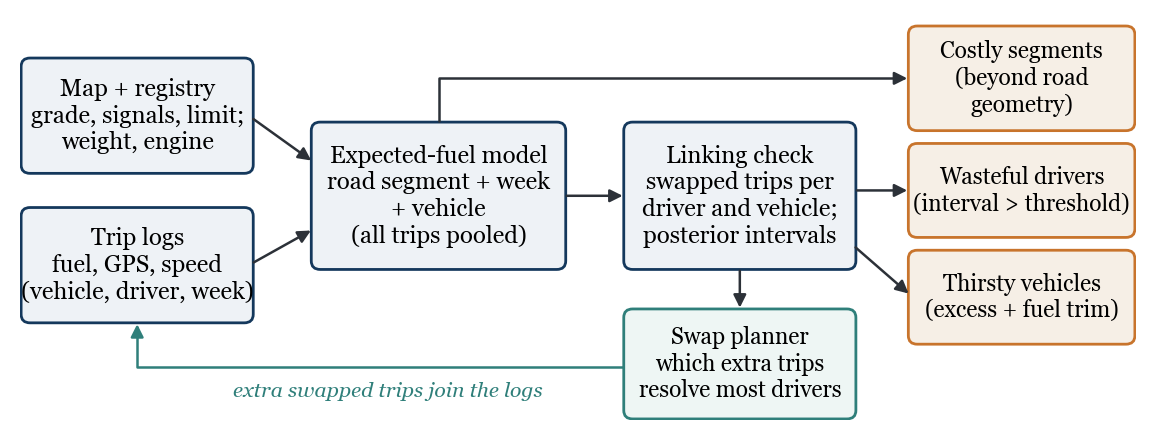}
\Description{Method overview}
\caption{\textbf{Figure 1.} Method overview. One expected-fuel model pools all trips; weeks in which vehicles change hands separate driver from vehicle; each output carries an uncertainty statement; the planner proposes the extra swaps that settle the most open driver decisions, and those trips join the logs.}\label{fig1}
\end{figure*}

The contributions are:

\begin{enumerate}
\tightlist
\item
  \textbf{Joint driver, vehicle and road-segment attribution} from mixed, sparse fleet data, with a per-driver report of whether the linking data suffice to judge that driver (Section 4).
\item
  \textbf{Decisions with controlled false accusations.} Flagging fewer than 1\% of innocent drivers, the method finds more wasteful drivers than a vehicle-adjusted ranking at every lending rate (at 10\% lending, 48\% at 0.45\% flagged against 20\% at 0.7\%; at 5\% lending, 37\% at 1.0\% against 14\% at 1.3\%), and the number of flags follows the number of wasteful drivers instead of a quota. Under ten departures from the evaluation world it wrongly flags at most 0.3\% of drivers within tolerance at the strict threshold and at most 0.6\% at a moderate one (Sections 6.2 to 6.4).
\item
  \textbf{A decision-focused swap planner} that beats random and variance-minimising swaps at every budget from 50 to 400 extra trips and at both lending rates tested (Section 6.5).
\item
  \textbf{Real-data vehicle and road outputs:} stable lists of costly road segments, at and beyond signalised intersections, and two stable, uncorrelated vehicle signals (Section 7).
\end{enumerate}

\section{Related work}\label{s2}

\subsection{Driver, vehicle and route effects on fuel}\label{driver-vehicle-and-route-effects-on-fuel}

The closest study is de Abreu e Silva et al. \cite{ref10}, who ask whether a bus operator's fuel use is driven by route, driver behaviour or vehicle type, using 488 drivers on 87 routes. Their model resolves vehicles by type, so an individual vehicle that burns too much cannot be singled out, and it does not address when drivers and vehicles can be separated or how many drivers are wrongly blamed. Ericsson \cite{ref11} and Lois et al. \cite{ref12} relate driving patterns and external factors to fuel use without per-driver and per-vehicle effects. Walnum and Simonsen \cite{ref13} find that driving behaviour explains a large share of fuel variation among heavy-duty trucks. Eco-driving research \cite{ref14}, \cite{ref15} and training studies with professional drivers \cite{ref16}, \cite{ref17} establish that driving style changes fuel use, by more than 10\% for city buses under the same conditions \cite{ref18}, which motivates driver scoring; usage-based insurance scores drivers from telematics in the same way, one driver per vehicle \cite{ref19}. Signal performance measures rate intersections by delay and arrivals on red \cite{ref20}, and eco-routing assigns fuel costs to road links from traffic and vehicle models \cite{ref21}, \cite{ref22}; neither measures a segment's fuel cost from fleet trips after removing driver and vehicle. None of these estimates driver, vehicle and road jointly or states when a driver can be judged.

\subsection{Two-way effects with limited mobility}\label{two-way-effects-with-limited-mobility}

Abowd, Kramarz and Margolis \cite{ref3} separated worker and firm effects through movers. Andrews et al. \cite{ref4} showed that few movers bias the estimated covariance of the two effects, Kline, Saggio and Sølvsten \cite{ref5} gave leave-out corrections for variance components, Bonhomme et al. \cite{ref6} compared corrections across countries, and Jochmans and Weidner \cite{ref23} tied the precision of fixed effects to the connectivity of the mover network. Crossed random-effects models \cite{ref24} are the shrinkage counterpart; in fuel studies they have estimated the variance of driver effects \cite{ref25}, not a verdict per driver. What we add to such a model is a report of which drivers the swaps make identifiable, a decision rule on intervals, and a planner for further swaps. The labour literature targets variance components of a whole population; a fleet needs a decision per driver, can schedule more movers, and has a third crossed effect, the road, estimated from all vehicles.

\subsection{Profiling, shrinkage, multiple testing and design}\label{profiling-shrinkage-multiple-testing-and-design}

Funnel plots flag a hospital only when its rate leaves a control limit around the standard \cite{ref7}; teacher value-added studies estimate unit effects under non-random assignment and shrink them toward the mean \cite{ref8}, \cite{ref9}; empirical Bayes formalises such shrinkage for many units \cite{ref26}, and the false discovery rate controls errors across many tests \cite{ref27}. We use interval rules from this line and add the fleet's own identification structure. Choosing extra observations to reduce posterior uncertainty is optimal experimental design \cite{ref28}; our planner weights the design toward drivers whose decision is still open instead of minimising total variance.

\section{Data}\label{s3}

We use the Vehicle Energy Dataset (VED) \cite{ref29}: on-board diagnostic and GPS logs of 383 personal vehicles in Ann Arbor, Michigan, from November 2017 to November 2018, with a static table of vehicle class, weight, engine and transmission. Of 197 gasoline vehicles with a mass-air-flow sensor we keep 196, estimating fuel from metered air at the stoichiometric ratio; the excluded vehicle reads exactly zero air flow in 67\% of its driving. Map attributes per GPS sample (grade, speed limit, intersections, traffic signals, stop signs, crossings, bus stops) come from the extended dataset eVED \cite{ref30}.

A \emph{road segment} in this paper is a directional road cell: a 0.0005\ensuremath{^\circ} grid cell (about 55 m by 41 m) crossed in one of four heading directions. Cells need no map matching and follow every road the fleet uses. Each trip is cut into cell visits; we keep visits of at least 30 m and cells visited by at least five vehicles. Fuel from metered air counts air drawn during deceleration fuel cut-off and does not count enrichment under full load, so it compresses the fuel difference between gentle and aggressive driving; the planted driver effects are defined on this same scale. The result is 1,128,917 visits to 17,375 segments in 14,221 trips, grouped into 4,574 vehicle-weeks. The target is log fuel per kilometre of a visit.

VED has no driver field; we treat each vehicle as driven by one person, the fully confounded case, with no ground truth for drivers. No public dataset records fuel with driver and vehicle identities where drivers change vehicles; studies with that structure use operator data that are not released \cite{ref10}. Two public datasets do record several drivers in one car on fixed routes, without swaps between vehicles: a Kia Soul driven by 10 drivers \cite{ref31} and a Hyundai Sonata driven by 4 \cite{ref32}. With the road and the realised speed profile removed, their drivers' fuel costs spread with a standard deviation of 0.137 (Kia, from 18\% below to 31\% above the average driver) and 0.056 (Sonata) in log units. Section 6 therefore evaluates the driver side by planting drivers into the real trips, at the assumed spread and at these two measured spreads, and Section 7 evaluates the vehicle and road outputs on the real data.

\section{Method}\label{s4}

\subsection{Expected fuel: road segment, week and vehicle}\label{expected-fuel-road-segment-week-and-vehicle}

For visit \(v\) of trip \(t\) on segment \(s\) in week \(w\) by vehicle \(c\), with log fuel per kilometre \(y_v\) and length \(\ell_v\) km,

\[ y_v = \mu + a_s + b_c + \omega_w + e_v , \]

fitted by length-weighted ridge regression with alternating updates (ridge 0.2 km of data on segments, 1 on vehicles and weeks). The segment effect \(a_s\) is the fuel cost of that road and direction for an average vehicle and week. On vehicle-segment pairs held out of the fit, segment, vehicle and week explain 64\% of the variance of the pair's mean log fuel per kilometre (45\% per single visit).

The trip residual \(z_t\) is the length-weighted mean of \(y_v - a_s - \omega_w\) over the trip's visits. It removes road and season and keeps what belongs to the trip: the vehicle, the driver and the trip's own noise. The method is two-stage: the road and week effects are estimated once from all trips and then treated as known in the trip model.

\subsection{Separating driver from vehicle}\label{separating-driver-from-vehicle}

For trip \(t\), driven by driver \(d(t)\) in vehicle \(c(t)\) with type attributes \(x_c\) (log weight, engine displacement, turbocharger, automatic transmission, with missing-value indicators), the trip model is

\[ z_t = \mu + x_{c(t)}^\top \gamma + u_{c(t)} + \delta_{d(t)} + \varepsilon_t , \qquad \operatorname{Var}(\varepsilon_t) = \phi\,(\alpha + \beta/\ell_t), \]

where \(u_c\) is the vehicle's deviation from its type and \(\delta_d\) the driver effect. Short trips are noisier per kilometre, and the floor \(\alpha\) keeps long trips from counting as noise-free; \(\alpha\) and \(\beta\) are fitted to squared residuals. The vehicle deviation has a prior \(u_c \sim N(0,\tau_c^2)\) estimated by expectation-maximisation. Type matters: across the 140 vehicles with at least 20 trips, the between-vehicle standard deviation of the trip residual falls from 0.22 to 0.11 in log units once type is accounted for (0.17 when each vehicle's type effect is predicted from the other vehicles), which is what lets a few swapped trips pin a driver down.

Driver and vehicle are separable only through swapped trips. For a driver who never leaves the assigned vehicle and is never replaced in it, the posterior reports a wide interval rather than a confident number. Driver effects are reported as contrasts with the fleet-average driver, \(\delta_d - \bar\delta\), with standard deviations from the full posterior covariance.

Two modes share the model. The \textbf{sensitive} mode puts a weak ridge prior on drivers (precision 1 in units of the noise scale \(\phi\)) and scores a driver only when the data suffice: posterior standard deviation at most 0.05, at least one trip in another vehicle, and at least one trip by another driver in the home vehicle (a driver without a home vehicle needs only the first two). Other drivers are reported as ``not enough linking data''. The \textbf{cautious} mode is a crossed random-effects model: it adds an empirical-Bayes prior \(\delta_d \sim N(0,\tau_d^2)\), scores every driver and shrinks weakly linked drivers toward the fleet average.

\subsection{Decisions and ranking}\label{decisions-and-ranking}

The fleet states a tolerance \(T\): how much worse than the average driver is acceptable. We use \(T = 0.10\) in log units, about 10.5\% more fuel per kilometre. A driver is flagged when the lower end of the 90\% posterior interval exceeds a threshold \(L \le T\). The \textbf{strict rule} uses \(L = T\); a lower \(L\) trades more detections for more false flags along a curve the fleet can read off (Section 6.3). We report \(L = 0.10\) (strict), 0.075 (moderate) and 0.05. Drivers are ranked by \(\zeta_d = (\hat\delta_d - T)/\mathrm{sd}_d\), the standardised distance of their estimate above the tolerance.

\subsection{Swap planner}\label{swap-planner}

The planner proposes extra trips of a chosen driver in a chosen vehicle. The model is linear and Gaussian, so the effect of one extra trip on the posterior covariance is a rank-one update that does not depend on the trip's fuel, and candidates can be scored before any trip is driven. We score a candidate trip of median length. The \textbf{decision-focused} planner greedily adds the trip that most reduces \(\sum_d w_d \operatorname{Var}(\delta_d - \bar\delta)\) under the cautious posterior, with \(w_d = \exp(-\zeta_d^2/2)\): drivers whose interval straddles the tolerance count most, drivers clearly below or above it count little. The weights are computed once from the starting posterior. With all \(w_d = 1\) it is the classical variance-minimising (A-optimal) design.

\subsection{Vehicle and road outputs}\label{vehicle-and-road-outputs}

A vehicle's \textbf{excess} is its mean trip residual (road and week removed) minus the value predicted from its type by regression across vehicles. A segment's \textbf{excess} is its effect \(a_s\) minus the effect predicted from its geometry (grade, absolute grade, speed limit, limit class) by gradient boosting under spatially blocked five-fold cross-validation. A second, \textbf{residual excess} also removes what mapped traffic control (signals, stop signs, crossings, intersections, bus stops) predicts.

\section{Evaluation protocol for the driver side}\label{s5}

We plant drivers into the real VED trips and keep each trip's real fuel noise. The road and week stage is estimated once on real fuel. Each of the 196 vehicles has a home driver. Lending happens in whole vehicle-weeks: each vehicle-week is driven by another random driver with probability \(r \in \{5, 10, 25\%\}\). Every driver has an innocent style drawn from \(N(0, 0.04^2)\). Ten percent of drivers are wasteful, with excess \(E \in \{0.10, 0.15, 0.20\}\) scaled by a trip's stop-and-go multiplier: each segment is scored 0.5 plus the percentile rank of its fleet idle share, and the trip's multiplier is the length-weighted mean over its segments rescaled to a fleet mean of 1, so waste shows more in city driving. These sizes follow published driver differences: driving style changes city-bus fuel use by 10 to 20\% \cite{ref18}, and eco-driving training saves 4 to 17\% \cite{ref17}, \cite{ref16}; \(E = 0.15\) (16\% more fuel) lies inside this range, and \(E = 0.10\) sits at the tolerance. A null world with style only tests false flags directly. Each configuration runs with 20 seeds, and we report means with 95\% bootstrap intervals over seeds; the 196 vehicles and their trips are the same in every seed, so the intervals describe this fleet. Planted effects enter at trip level after the road stage, which assumes that drivers do not choose roads according to their waste; Section 6.4 relaxes several other assumptions. Planting drivers on every visit and re-estimating the road, vehicle and week stage on the planted fuel (10 seeds, 10\% lending) changes little: the cautious ranking quality falls by 0.011 (95\% interval 0.007 to 0.014), the share of wasteful drivers found at \(L = 0.05\) from 50\% to 46\% on the same 10 seeds, and the share of innocent drivers flagged stays at 0.4\%.

A flag is \textbf{false} when the flagged driver was not planted as wasteful and \textbf{wrong} when the driver's true effect, relative to the fleet-average driver, is below \(T\). The two differ when innocent drivers vary enough that some of them truly exceed the tolerance.

We compare our two modes with three alternatives. \textbf{Driver average} ranks drivers by mean trip residual and flags the worst 10\%; it is the common fleet report, with road and season already removed. \textbf{Vehicle-adjusted ranking} uses the sensitive mode's point estimate, with vehicle and type removed, and flags the worst \(k\%\); it differs from the cautious mode both in shrinkage and in the decision rule, so we also rank the \textbf{cautious posterior mean} and flag its worst \(k\%\), which separates the two. \textbf{False-discovery control} applies the Benjamini-Hochberg procedure at level 0.10 \cite{ref27} to the sensitive mode's one-sided p-values for \(\delta_d - \bar\delta > T\), over the drivers it scores.

\section{Results: drivers}\label{s6}

\subsection{Swaps make drivers identifiable}\label{swaps-make-drivers-identifiable}

\begin{figure}[tbp]
\centering
\includegraphics[width=\linewidth]{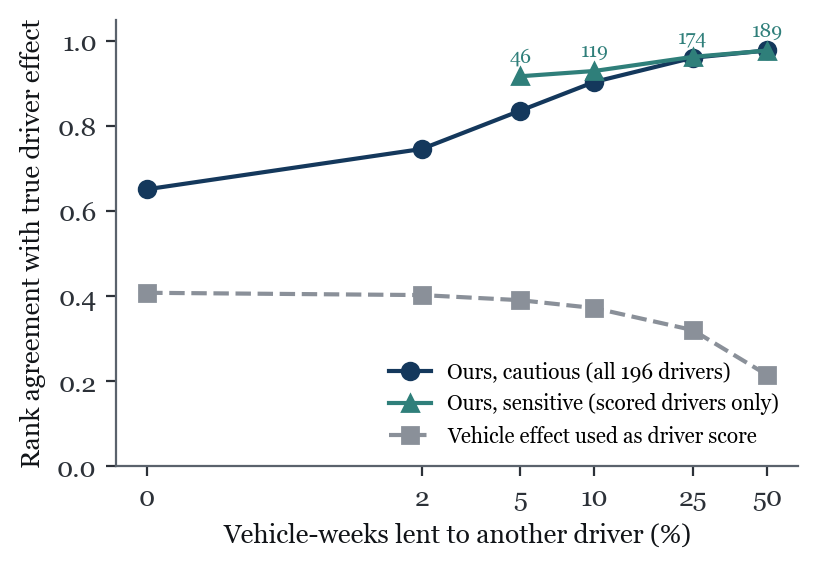}
\Description{Rank agreement vs lending}
\caption{\textbf{Figure 2.} Spearman agreement between estimated and true driver effects as the share of vehicle-weeks lent grows (Section 4 model, driver effects \(N(0, 0.10^2)\), 10 seeds). Numbers above the sensitive curve give how many of the 196 drivers it scores. Using the vehicle's mean trip residual (road and week removed) as its driver's score gets worse as lending grows because it then mixes several drivers. Horizontal axis linear below 2\% and logarithmic above.}\label{fig2}
\end{figure}

Figure 2 isolates identification: drivers differ by \(N(0, 0.10^2)\) and nothing else. Without lending the cautious estimate of a driver is a shrunken share of its vehicle's deviation from type, which here agrees with the true driver ranking at 0.65 because the planted driver spread (0.10) is comparable to the vehicle spread left after type (0.11); this is the vehicle confound, not identification. Lending 2\% of vehicle-weeks raises agreement to 0.75, 5\% to 0.84 and 10\% to 0.90. The sensitive mode scores no driver without lending, about 2 at 2\%, 46 at 5\% and 119 at 10\%, and on the drivers it scores it agrees at 0.92 to 0.98. Using the vehicle's mean trip residual as the driver's score, the implicit practice when each driver has one vehicle, falls from 0.41 to 0.22 as lending grows.

\subsection{False flags and ranking quality}\label{false-flags-and-ranking-quality}

\phantomsection\label{tab1}
\begin{table*}[t]
\centering
\caption{\textbf{Table 1.} Driver decisions, 20 seeds. Second column: share of drivers flagged when nobody is wasteful (maximum over lending rates), by the worst-10\% quota for ranking rows and by the strict rule for the rows ranked by \(\zeta\). Right columns: ranking quality (average precision; a random ranking scores 0.10) with wasteful excess \(E = 0.15\). Interval modes rank by \(\zeta_d\); unscored drivers rank last in the sensitive mode.}
\small\setlength{\tabcolsep}{4pt}%
\small
\setlength{\tabcolsep}{4pt}
\begin{tabularx}{\textwidth}{>{\hsize=1.769\hsize\raggedright\arraybackslash}X >{\hsize=1.267\hsize\raggedright\arraybackslash}X >{\hsize=0.627\hsize\raggedright\arraybackslash}X >{\hsize=0.669\hsize\raggedright\arraybackslash}X >{\hsize=0.669\hsize\raggedright\arraybackslash}X}
\toprule
Rule & Innocent flagged, null world & r = 5\% & r = 10\% & r = 25\% \\
\midrule
Driver average, worst 10\% & 10.2\% & 0.20 & 0.22 & 0.27 \\
Vehicle-adjusted, worst 10\% & 10.2\% & 0.50 & 0.68 & 0.90 \\
Ours, cautious mean, worst 10\% & 10.2\% & 0.69 & 0.81 & 0.92 \\
Ours, sensitive, ranked by \(\zeta\) (drivers scored) & \ensuremath{\leq} 0.13\% & 0.29 (48) & 0.60 (120) & 0.82 (174) \\
Ours, cautious, ranked by \(\zeta\) & \ensuremath{\leq} 0.03\% & \textbf{0.70} & \textbf{0.82} & \textbf{0.92} \\
\bottomrule
\end{tabularx}
\end{table*}

When nobody is wasteful, every ranking rule flags 10\% of the fleet by construction; the sensitive strict rule flags at most 0.13\% of drivers and the cautious strict rule at most 0.03\% (Table 1). With wasteful drivers present, the cautious model ranks them best at every lending rate, by the widest margin when lending is rare (0.70 against 0.50 at 5\%); at 25\% lending every driver is well linked and the rankings coincide. The 90\% intervals cover the true driver effect for 87 to 89\% of drivers in the cautious mode and 85 to 86\% in the sensitive mode. A vehicle-week random effect in the trip model, which absorbs the week-level variation of a lent vehicle, brings coverage to 88 to 90\% in both modes with unchanged ranking quality.

\subsection{Accusations against detections}\label{accusations-against-detections}

\begin{figure}[tbp]
\centering
\includegraphics[width=\linewidth]{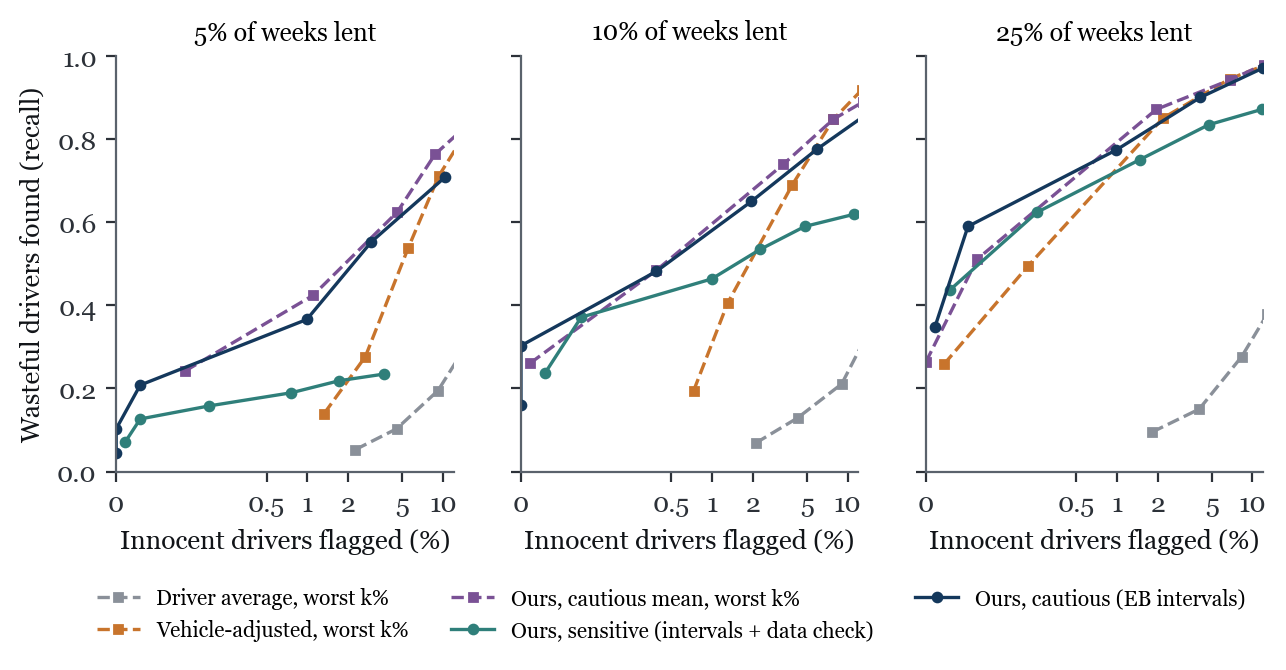}
\Description{Trade-off curves}
\caption{\textbf{Figure 3.} Share of wasteful drivers found against share of innocent drivers flagged, \(E = 0.15\), 20 seeds. Interval rules move along the curve by changing the threshold \(L\) (0.10 down to \(-0.025\)); ranking rules by changing the flagged share (2.5 to 20\%). Horizontal axis linear below 0.5\% and logarithmic above.}\label{fig3}
\end{figure}

Figure 3 compares the rules at matched false-flag rates. At 10\% lending, with \(L = 0.05\), the cautious mode finds 48\% of wasteful drivers while flagging 0.45\% of innocent ones; the vehicle-adjusted ranking finds 20\% at 0.7\% and 41\% at 1.3\%. At 5\% lending the cautious mode finds 37\% at 1.0\% (\(L = 0.025\)), the ranking 14\% at 1.3\%. At 25\% lending the cautious mode finds 59\% at 0.14\% (\(L = 0.075\)), the ranking 26\% at 0.06\% and 50\% at 0.34\%. The gap narrows as more innocent drivers are flagged, and the ranking catches up near 2\% flagged at 25\% lending, 4\% at 10\% and 9\% at 5\%; the driver average stays far below both everywhere.

Ranking the cautious posterior mean traces nearly the same curve as the cautious interval rule (at 10\% lending its worst 5\% gives 48\% found at 0.45\% flagged), so the detection gain over the vehicle-adjusted ranking comes from the crossed random-effects shrinkage. Under the interval rule the number of flags also follows the number of wasteful drivers. When nobody is wasteful a quota still flags its \(k\%\), while the cautious rule at \(L = 0.05\) flags 0.05\%, 0.4\% and 1.3\% of drivers at 5, 10 and 25\% lending, and at \(L = 0.075\) at most 0.1\%.

The waste size moves detection, not false flags (same protocol, 20 seeds each). At 10\% lending the cautious ranking quality is 0.57, 0.82 and 0.94 for \(E = 0.10\), 0.15 and 0.20, against 0.45, 0.68 and 0.83 for the vehicle-adjusted ranking, and the cautious rule at \(L = 0.05\) finds 19\%, 48\% and 72\% of wasteful drivers while wrongly flagging at most 0.6\% of drivers within tolerance. At \(E = 0.10\) a wasteful driver's effect sits at the tolerance itself, where the rule is designed not to flag.

\subsection{Stress tests}\label{stress-tests}

\begin{figure*}[t]
\centering
\includegraphics[width=\textwidth]{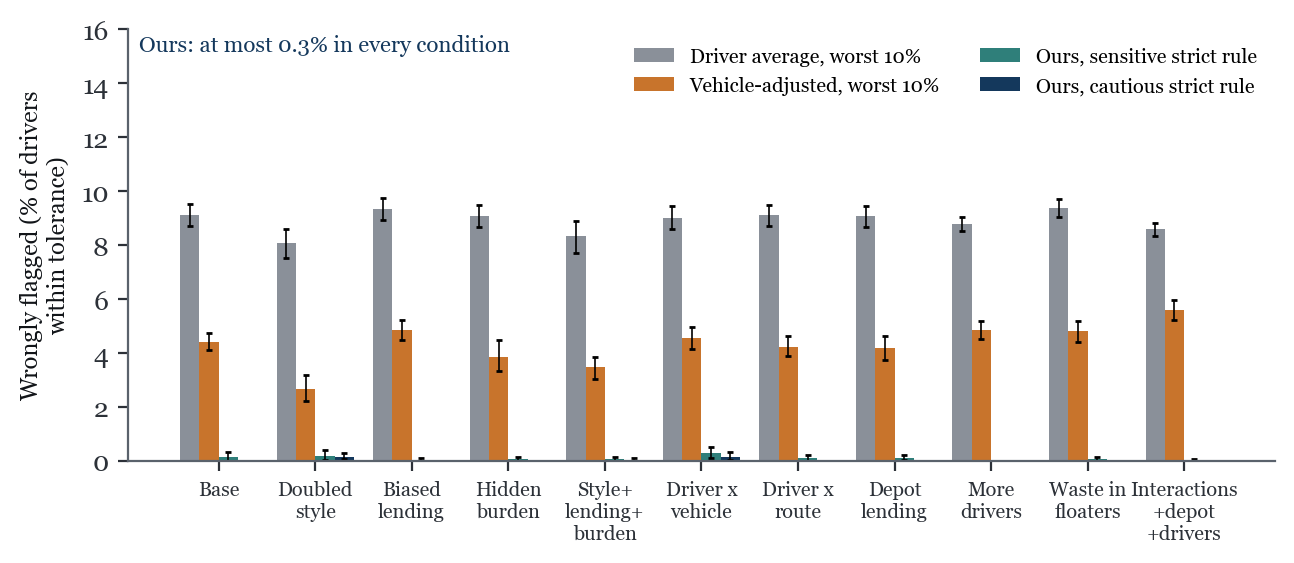}
\Description{Stress tests}
\caption{\textbf{Figure 4.} Drivers wrongly flagged (true effect below the tolerance) in the base world and ten departures from it, 10\% lending, \(E = 0.15\), 20 seeds, 95\% intervals over seeds. Our two modes are the near-zero bars on the right of each group.}\label{fig4}
\end{figure*}

We break the evaluation world one assumption at a time and in combination (Figure 4): innocent drivers vary twice as much (standard deviation 0.08); lending favours busy weeks, with 70\% of lent weeks going to a pool of ``floater'' drivers; 10\% of innocent drivers carry an unmodelled +6\% burden such as heavier loads; each driver-vehicle pair has its own unmodelled interaction (standard deviation 0.04); each driver's effect depends on the share of city driving; vehicles are lent only within ten depots; 98 extra drivers without a home vehicle share the lent weeks; and half of the wasteful drivers are floaters. Two worlds combine departures: the first three together, and the driver-vehicle interaction, driver-route interaction, depot lending and extra drivers together. In every world our strict rules wrongly flag at most 0.3\% of the drivers within tolerance (upper 95\% limit 0.5\%), while the driver average wrongly flags 8 to 9.4\% of them and the vehicle-adjusted ranking 2.7 to 5.6\%.

The wrong-flag rate stays low in every condition, and the departures show up elsewhere. Unmodelled driver-vehicle interactions lower interval coverage to 0.78 to 0.81; adding drivers who have few trips lowers the share of wasteful drivers flagged by the strict rule from 16 to 24\% to 5 to 9\%, since a driver with few trips cannot be judged confidently. False-discovery control at level 0.10 is more conservative still: it wrongly flags at most 0.03\% of drivers but finds fewer wasteful drivers than the sensitive strict rule in every condition (12\% against 24\% in the base world). At the relaxed thresholds of Section 6.3, with the lower interval bound required to exceed 0.075, the cautious mode wrongly flags at most 0.6\% of drivers within tolerance in every world (upper 95\% limit 0.9\%) and finds 26 to 43\% of wasteful drivers in nine of the eleven; flagging its worst 2.5\%, the vehicle-adjusted ranking wrongly flags up to 1.3\% and finds 13 to 22\%. At \(L = 0.05\) the cautious mode finds 42 to 55\% of wasteful drivers in nine worlds and wrongly flags at most 1.1\%, rising to 2.0\% when innocent drivers vary twice as much. In both comparisons the exception is the world with many drivers who have few trips, where every rule finds fewer wasteful drivers.

\textbf{Driver spreads measured on real shared cars.} We rerun the base world with the innocent style spread set to the two measured values (normal with standard deviation 0.056 or 0.137, and, at 10\% lending, resampled from the ten Kia drivers), 20 seeds each. At the Kia spread a quarter of the innocent drivers (46 of 196) truly exceed the tolerance, so a flag on a driver who was not planted as wasteful is often correct; the relevant error is a flag on a driver below the tolerance. At both spreads and every lending rate the strict rules wrongly flag at most 0.3\% of drivers within tolerance, and the moderate threshold \(L = 0.075\) at most 1.5\%; the headline threshold \(L = 0.05\) rises to 1.7\% (Sonata) and 2.6 to 2.9\% (Kia) at 10\% lending, because a wide spread puts many innocent drivers just below the tolerance. At the Kia spread and 10\% lending the strict cautious rule finds 47\% of all drivers above the tolerance (63\% with the resampled Kia drivers), while a worst-5\% ranking can find at most a fifth of them and finds 20 to 21\%. Ranking quality against the true above-tolerance drivers is 0.93 for the cautious mode, 0.89 for the vehicle-adjusted ranking and 0.54 for the driver average.

\subsection{Which swaps to schedule}\label{which-swaps-to-schedule}

\begin{figure}[tbp]
\centering
\includegraphics[width=\linewidth]{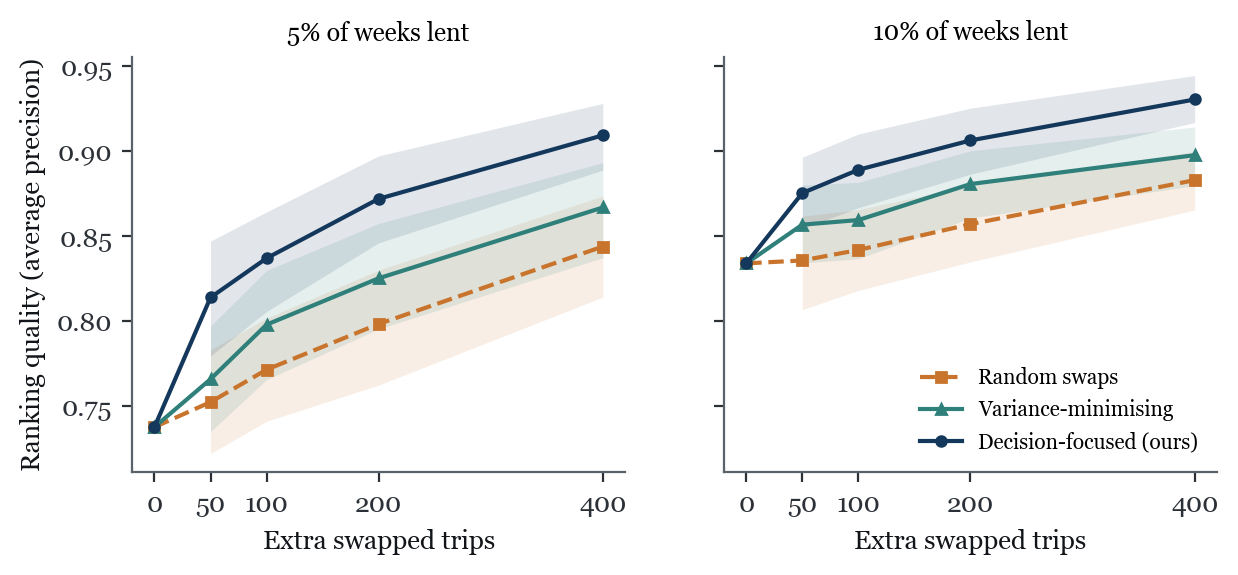}
\Description{Planner sweep}
\caption{\textbf{Figure 5.} Ranking quality (cautious mode) after 50 to 400 extra trips chosen by each planner, \(E = 0.15\), 20 seeds; bands are 95\% intervals over seeds. All planners share the same seeds and the same real trips per vehicle, so their paired differences are much tighter than the bands.}\label{fig5}
\end{figure}

A planned trip of driver \(d\) in vehicle \(c\) copies a real trip of vehicle \(c\), with its residual, length and stop-and-go multiplier, and adds driver \(d\)'s style and waste, so the evaluation uses real trip noise rather than the model's Gaussian; every planner draws from the same copied trips. Decision-focused swaps raise ranking quality more than random or variance-minimising swaps at every budget and at both lending rates (Figure 5). With 10\% lending and 200 extra trips (1.4\% of the fleet's trips), ranking quality rises from 0.834 to 0.906, against 0.857 for random and 0.881 for variance-minimising swaps; the paired gain over random swaps is 0.049 (95\% interval 0.035 to 0.063, better in 18 of 20 seeds). The planned trips also move drivers across the strict rule: the sensitive mode flags 49\% of wasteful drivers after decision-focused swaps against 30\% after random swaps, with at most 0.15 false flags per fleet (0.35 at 5\% lending). With 5\% lending the gain over random swaps is 0.062 to 0.074 at every budget.

\section{Results: vehicles and road segments (real data)}\label{s7}

\subsection{Costly road segments}\label{costly-road-segments}

Over the 17,172 segments with complete map attributes, map attributes explain 43\% of the variance of segment fuel effects under spatially blocked cross-validation, 29\% from geometry alone and 47\% with the fleet's idle share added. The segment excess beyond geometry separates segments with a traffic signal from those without at AUC 0.84: signalised segments cost 54\% more than their geometry predicts, and 45\% of the costliest 5\% of segments carry a signal against 9\% of all segments (Figure 6). The costliest segments are also where vehicles idle: their fleet idle share is 0.195 against 0.048 for all segments. The residual excess, which also removes mapped traffic control, still varies widely (standard deviation 0.33 against 0.37 before) and singles out a different set: only 5.2\% of its costliest 5\% carry a signal, while their idle share is 2.4 times the fleet average and their speed limits are lower than average. These are segments where vehicles queue without a mapped control, candidates for a fleet to route around and for a city to inspect.

In fuel, the costliest 5\% of segments by excess beyond geometry carry 5.1\% of the distance the fleet drove and 409 litres of excess fuel, 7.0\% of all fuel used on mapped segments; the costliest 5\% by residual excess carry 304 litres, 5.2\%. Segment costs do not reflect when the fleet drives: adding ten time-of-day and weekday bands (trip start in local time) to the road stage gives band effects within \ensuremath{\pm}2.3\%, segment effects that rank identically (Spearman 1.00), and keeps 96 to 97\% of the costliest 5\% of segments under both excess measures.

\begin{figure}[tbp]
\centering
\includegraphics[width=\linewidth]{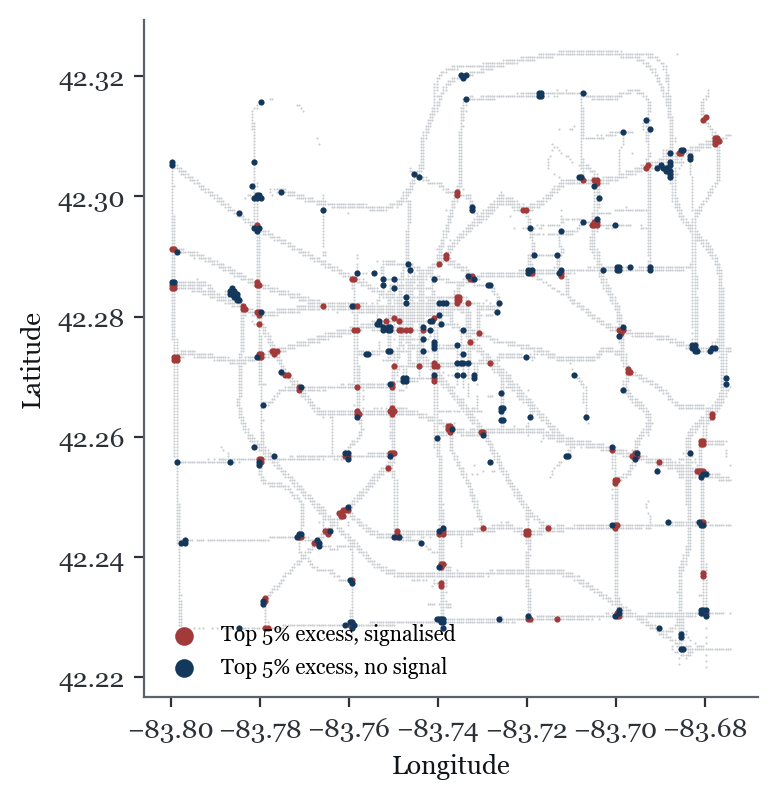}
\Description{Costly segments map}
\caption{\textbf{Figure 6.} Ann Arbor road segments in VED (grey) and the costliest 5\% by excess beyond geometry, split by whether eVED records a traffic signal there.}\label{fig6}
\end{figure}

A list of costly segments is useful only if it does not depend on which vehicles happened to drive there. We split the vehicles at random into two halves, five times, and recompute every segment's effect and excess from each half alone. Over about 7,100 segments with at least 1 km of driving in each half, segment effects agree at 0.94 to 0.95, excess beyond geometry at 0.91 and residual excess at 0.89 (Spearman), and the two top-5\% lists share 77 to 80\% and 72 to 77\% of their segments. Segment costs are a property of the road, measured consistently by different vehicles.

\subsection{Vehicles: excess fuel and fuel trim}\label{vehicles-excess-fuel-and-fuel-trim}

Vehicle type explains 76\% of the spread of vehicle levels in sample and 40\% in leave-one-out prediction. After road, week and type, the vehicles' excess fuel spans \(-11\%\) to \(+13\%\) between the 10th and 90th percentiles. Type adjustment reshapes the list a fleet would act on: 9 of the 14 vehicles in the raw worst 10\% by fuel per kilometre leave it, while road and week correction alone moves one.

Vehicles also report their long-term fuel trim, the engine controller's learned fuelling correction, which our earlier work uses as a fleet alarm for fuelling faults \cite{ref33}. Computed separately from odd and even weeks, the excess and the trim are both stable properties of a vehicle (Spearman 0.93 and 0.98 across the 123 vehicles with enough trips in both halves), and the two are uncorrelated (Spearman 0.01 across the 128 vehicles that log the trim; 95\% interval about \ensuremath{\pm}0.17). This follows from the measurement: fuel estimated from metered air does not include the trim's correction, so the excess measures how much energy the vehicle uses (mass, drag, tyres, idling), and the trim measures the condition of the fuelling system. Adding the trim's correction back into the fuel estimate makes the two correlate (0.43). In VED each vehicle has one driver, so the excess here is that of the vehicle together with its usual driver; in a fleet with lending the trip model separates the two. A vehicle verdict reports both signals; a fuel score computed from metered air does not see a fuelling fault.

\section{Discussion}\label{s8}

\textbf{What a fleet needs.} Trip logs with fuel or air flow, GPS, vehicle and driver identities, a vehicle registry and map attributes. The method needs no labels. It needs some lending: with 5\% of vehicle-weeks lent the sensitive mode can judge 46 of 196 drivers and with 10\% it can judge 119 (Figure 2), the per-driver report shows who is not yet identifiable, and the planner says which swaps help most.

\textbf{What is at stake.} On the real fleet, vehicles differ in excess fuel by \ensuremath{-}11\% to +13\% between the 10th and 90th percentiles after road, season and type, and the costliest 5\% of road segments waste 7.0\% of all fuel used on mapped segments. Every litre of fuel avoided also avoids about 2.3 kg of CO\textsubscript{2}. A wasteful driver at the planted size uses 16\% more fuel than the average driver, so each correct flag that leads to coaching is worth that share of the driver's fuel, and each wrong flag costs the fleet a coaching session and a driver's trust; the threshold sets the balance.

\textbf{Choosing the operating point.} The cautious mode suits fleets that rank and coach; the sensitive mode suits fleets that act only on drivers they can judge and want an explicit ``not enough data'' answer for the rest. The tolerance and decision threshold set the position on the curves of Figure 3, which a fleet chooses from its own cost of a wrong accusation.

\textbf{Scope.} Driver results are measured on planted drivers with the vehicle, road and season structure and the trip noise of a real fleet, at driver spreads up to those measured among drivers sharing one car; vehicle and road results are measured on real data. The data cover gasoline vehicles in one city over one year, and a road segment is a directional grid cell. The method applies unchanged to operator data with driver identities across vehicles, such as those of bus fleets \cite{ref10}.

\section{Conclusion}\label{s9}

Fleet fuel data can say which drivers, vehicles and road segments waste fuel when the method uses the weeks in which vehicles change hands, reports which drivers it cannot yet judge, and decides from intervals rather than league tables. Flagging under 1\% of innocent drivers it finds more than twice as many wasteful drivers as a vehicle-adjusted ranking when lending is rare, its flags follow the number of wasteful drivers rather than a quota, at a moderate threshold it keeps wrong flags at or below 0.6\% under ten departures from the evaluation world and at or below 1.5\% at driver spreads measured on real shared cars, and targeted swaps settle open decisions faster than random or variance-minimising ones. On real data the same model yields stable lists of costly road segments, at and beyond signals, and two stable, uncorrelated signals per vehicle.

\section*{Statements}\label{statements}

\textbf{Data availability.} The Vehicle Energy Dataset and eVED are public. Scripts, data derived from VED and all result files are deposited at Zenodo, \href{https://doi.org/10.5281/zenodo.25253655}{10.5281/zenodo.25253655}.

\textbf{Funding.} This research received no specific grant from any funding agency in the public, commercial or not-for-profit sectors.

\textbf{Conflict of interest.} The authors declare no conflicts of interest.

\textbf{Ethics approval and consent.} Not applicable: the study uses public, anonymised vehicle data and involves no human participants.

\textbf{Author contributions (CRediT).} Alexander Apartsin: conceptualization, methodology, software, formal analysis, investigation, data curation, visualization, writing (original draft). Yehudit Aperstein: methodology, validation, writing (review and editing), supervision.

\raggedbottom

\end{document}